\documentclass[a4paper, 10pt, twocolumn]{article} 
\usepackage[british]{babel}
\usepackage{microtype}
\usepackage{amsmath,amsfonts,amsthm}
\usepackage[svgnames,table]{xcolor}
\definecolor{GammaDarkGreen}{rgb}{0.113,0.278,0.2745}
\definecolor{GammaCharcoal}{rgb}{0.0706, 0.0706, 0.0706}
\definecolor{GammaRed}{HTML}{B71325}
\definecolor{GammaGreen}{HTML}{004846}
\usepackage{booktabs}
\usepackage{lastpage}
\usepackage{graphicx}
\usepackage{enumitem}
\setlist{leftmargin=*,itemsep=0.4ex,parsep=0ex,topsep=0.8ex,partopsep=0ex}
\setlist[itemize]{label=\color{GammaRed}$\triangleright$}
\usepackage{sectsty}
\chapterfont{\normalfont\Large\color{GammaRed}}
\sectionfont{\normalfont\Large\color{GammaRed}}
\subsectionfont{\normalfont\large\color{GammaCharcoal}}
\subsubsectionfont{\normalfont\normalsize\color{GammaGreen}}

\usepackage{subfig}

\usepackage{caption}
\DeclareCaptionLabelFormat{abbrevfig}{\color{GammaRed}Fig.\ #2}
\DeclareCaptionLabelFormat{abbrevtab}{\color{GammaRed}Tab.\ #2}
\usepackage[pdftex]{hyperref}
\pdftrailerid{}
\hypersetup{colorlinks=true,linkcolor=GammaDarkGreen,citecolor=GammaDarkGreen,filecolor=GammaDarkGreen,urlcolor=GammaDarkGreen}

\addto\extrasenglish{%
}

\usepackage{geometry}
\usepackage[utf8]{inputenc}
\usepackage[T1]{fontenc}
\IfFileExists{nimbusmononarrow.sty}{\usepackage{nimbusmononarrow}}{}
\usepackage{tgheros}
\usepackage{sansmath}
\usepackage{fancyhdr}
\usepackage{titling}

\newcommand{\authorstyle}[1]{{\large\color{GammaCharcoal}#1}}
\newcommand{\institution}[1]{{\footnotesize\itshape\color{GammaDarkGreen}#1\/}}

\pretitle{%
    \noindent
    \begin{minipage}[t]{0.63\textwidth}\vspace{20pt}
        \LARGE\color{GammaRed}
}

\posttitle{%
    \end{minipage}%
    \hfill
    \begin{minipage}[t]{0.33\textwidth}\vspace{-50pt}
        \raggedleft
        \includegraphics[width=\linewidth]{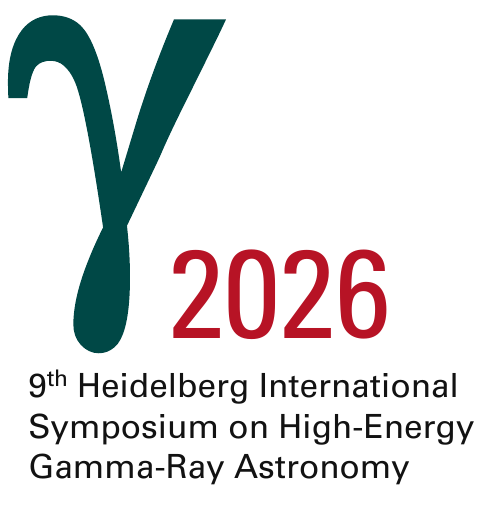}
    \end{minipage}%
}

\preauthor{\color{GammaDarkGreen}}
\postauthor{}
\predate{\begin{flushleft}\large\color{GammaRed}}
\postdate{\par\end{flushleft}}

\usepackage{lettrine}
\usepackage{xstring}
\newcommand{\initial}[1]{\lettrine[lines=2,findent=4pt,nindent=0pt]{\color{GammaRed}\emph{#1}}{}}
\newcommand{\lettrineabstract}[1]{\StrLeft{#1}{1}[\firstletter]\initial{\firstletter}\emph{{\StrGobbleLeft{#1}{1}}}}

\usepackage{amsmath}
\usepackage{natbib}
\usepackage{multicol}

\title{
    Learning to Remove Interstellar Emission via Latent Space Alignment
}

\author{
	\authorstyle{S.~Dumen\v{c}i\'{c}\textcolor{GammaDarkGreen}{\textsuperscript{1}}, S.~Bhattacharyya\textcolor{GammaDarkGreen}{\textsuperscript{1}}, G.~Principe\textcolor{GammaDarkGreen}{\textsuperscript{2}}, D.~Malyshev\textcolor{GammaDarkGreen}{\textsuperscript{3}}, G.~Zaharija\v{s}\textcolor{GammaDarkGreen}{\textsuperscript{1}}, R.~Ruiz De Austri\textcolor{GammaDarkGreen}{\textsuperscript{4}}, S.~Caron\textcolor{GammaDarkGreen}{\textsuperscript{5}} 
    }
	\newline\newline
    {\footnotesize
        \textsuperscript{\color{GammaDarkGreen}1}\institution{CAC, University of Nova Gorica,} \textsuperscript{\color{GammaDarkGreen}2}\institution{INFN, Trieste,}
        \textsuperscript{\color{GammaDarkGreen}3}\institution{ECAP, Friedrich-Alexander University,}
        \textsuperscript{\color{GammaDarkGreen}4}\institution{IFIC, University of Valencia,}
        \textsuperscript{\color{GammaDarkGreen}5}\institution{NIKHEF, Amsterdam}
    }\\
}

\newcommand{\website}{\href{https://plan.events.mpg.de/event/543/}{Proceedings of the 9th Heidelberg Gamma-Ray Symposium}} 

\begin{document}
\sansmath\maketitle
\thispagestyle{fancy}

\lettrineabstract{Accurately modelling and removing the Diffuse Interstellar Emission (IEM) is key to detecting and characterizing $\gamma$-ray sources and uncovering faint or novel astrophysical signals in Fermi-LAT data. In this work, we investigate representation learning for simulated Fermi-LAT $\gamma$-ray maps using a deep neural network (DNN) trained exclusively on the reconstruction of the $\gamma$-ray background. We show that the learned compressed latent space naturally separates diffuse background and source populations, with total-sky (background + source) maps forming a continuum between them according to background dominance. Building on this structure, we apply latent space alignment to map total-sky representations toward the background manifold, establishing a compact and flexible foundation for background subtraction and future conditional generative tasks. }

\section{Introduction}

Gamma $(\gamma)$-rays are the highest-energy form of electromagnetic radiation and play an important role in the study of the high-energy (HE) universe. Unlike charged cosmic rays, photons are not deflected by magnetic fields during their propagation through space. Because of this, $\gamma$-rays preserve information about the direction of their sources and allow us to study distant astrophysical objects.  

Space-based instruments, such as the Fermi Gamma-ray Space Telescope, are used for observations in the HE $\gamma$-ray domain up to a few 100s of GeV \citep{Atwood2009}. The Fermi-LAT has been operating continuously since 2008, and its long operational time and improved sensitivity compared to previous $\gamma$-ray telescopes (ex: EGRET \citep{Thompson2008}) enabled many important discoveries: from producing catalogs of $\gamma$-ray sources \citep{acero3fgl, 4fgl2020, Abdollahi2022} to the discovery of the large $\gamma$-ray structures known as the Fermi Bubbles \cite{FermiBubble}, and the observation of an excess of $\gamma$-rays near the Galactic Center \cite{FermiGCE}. However, our incomplete knowledge of the diffuse Interstellar Emission Model \citep[IEM,][]{Strong:1998fr, 2007ARNPS..57..285S, 2016ApJS..223...26A} remains a key limitation for $\gamma$-ray astronomy. Predictions of the Galactic diffuse $\gamma$-ray background carry significant uncertainties, which stem from several factors: how interstellar gas is distributed, especially in the direction of the Galactic center; where cosmic-ray (CR) sources are located; and how CRs propagate and lose energy in the Galactic radiation fields.
 
The increasing amount of available astrophysical data and improvements in computing resources have enabled the use of advanced Machine Learning (ML) methods beyond traditional statistical approaches.  In this work, we focus on learning compressed and informative latent representations of the simulated Fermi-LAT $\gamma$-ray data and exploring how these representations can be aligned to separate physical components ($\gamma$-ray sources and background) of the sky. Using a Convolutional Autoencoder (CAE), we map high-dimensional photon-count maps into a low-dimensional latent space that preserves the essential morphological features of the emission. Rather than treating background removal purely in pixel space, we investigate the structure of the learned latent space, especially how IEM, $\gamma$-ray sources, and their combined total count maps organize within this space. Then we demonstrate how a simple latent space alignment task with a 3-layer Fully Connected Network (FCN) (also called a Dense Network) can be used to map total-sky representations toward the background component. Beyond the background subtraction itself, establishing a well-structured and modifiable latent representation provides a natural starting point for future conditional generative workflows incorporating auxiliary information like text, metadata, etc. 

The remaining sections in this paper are organized as follows: In Section \ref{sec:methods}, we describe the full training pipeline; In Section \ref{sec:results}, we show the results and discuss approaches to understand and investigate the latent space of the CAE and discuss current shortcomings. Finally, in Section \ref{sec:concl}, we conclude and discuss our plans for future improvements.  The full pipeline is available online at GitHub\footnote{\href{https://github.com/sanjadu/BachelorThesis-Fermi-LAT}{GitHub Link} \includegraphics[height=4.0mm]{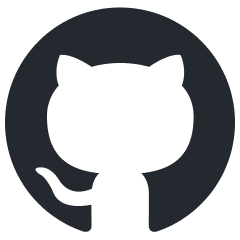}}.

\section{Methods}\label{sec:methods}

\subsection{Description of the Training Data}

For this work, we have used simulated $\gamma$-ray sky patches generated to mimic observations from the Fermi Large Area Telescope \citep{Atwood2009}. In particular, we took the training data prepared in \cite{bhattacharyya2026}, but focus only on the 1–2 GeV energy range for this work. The full sky maps are divided into small patches ($64\times 64$ pixels, covering $\sim 10^{\circ} \times 10^{\circ}$ of sky) via the Healpix pixelization scheme and these patches are essentially photon counts representing an infinite-statistics scenario. We have currently tested our method for 1-2 GeV data as a proof-of-concept study, motivated by practical considerations. In this range, the LAT point-spread function is relatively narrow ($\sim 0.2 ^{\circ}$) compared to lower energies, while photon statistics remain substantially higher than at higher energy bins ( $>2$ GeV), where source counts are negligible. This energy band, therefore, provides a well-balanced regime to avoid the effects of a worse PSF and low statistics.  The simulated dataset is based on 10 years of Fermi-LAT observations and includes common point sources like Active Galactic Nuclei and Pulsars; for the IEM, the latest Fermi-LAT background model (\texttt{gll\_iem\_v4}) \citep{4fgl2020} was used.  

Because the data are simulated, we created three arrays for each sky patch: background-only contributions, source-only contributions, and the original patch (i.e., the sum of background and source contributions), which we call the total patches.

\subsection{Background reconstruction with CAE}\label{sec:CAE-train}

To reconstruct the background patches, we have used a Convolutional Autoencoder (CAE), a type of neural network designed to reconstruct its input (Figure \ref{fig:autoencoder}). It consists of two main parts: an encoder and a decoder. The encoder compresses the input image ($x$) into a lower-dimensional representation called the latent vector ($z = g_{\phi}(x)$) via a parametrized neural netowrk $g_{\phi}$; while the decoder, another parametrized neural network $(f_{\theta})$, uses those representations to reconstruct the original patch $(x' = f_{\theta}(g_{\phi}(x)))$. Both parts are jointly optimized during training by minimizing a reconstruction loss.  The reconstruction loss for our work is a combination of Binary Cross-Entropy (BCE) and Structural Similarity (SSIM), where BCE compares the differences between individual pixel values, while SSIM evaluates the structural similarity between the original and reconstructed images.

The dataset was divided into $65\%$ training, $15\%$ validation and $20\%$ test using \texttt{train\_test\_split} from scikit-learn\footnote{https://scikit-learn.org/stable/} \citep{scikit-learn} with a fixed random state so that the same split remains reproducible during different runs. Further, the patches were scaled first; we tested two different scaling schemes: square root and arc hyperbolic sine. And then they were normalized so that each patch has values between 0 and 1. These pre-processing steps are important since our data (patches) arrays are essentially photon counts, which could vary from 0 to a very large number ($\mathcal{O}(10^3)$), and this could affect the training of the CAE. 

To find the optimal network configuration, we tested different values of the latent dimension (64, 128, 192, and 256) as hyperparameters. The training process and hyperparameter optimization were managed using the Weights \& Biases platform \footnote{https://wandb.ai/site}, which allowed us to monitor and compare the performance of different configurations. The selection of the best configuration (for example, latent dimension 192) was based on the optimal values of validation loss. The analysis pipeline was implemented in Python with TensorFlow \footnote{https://www.tensorflow.org/} for building and training the neural network \cite{abadi2016tensorflow}

\subsection{Background removal with latent space alignment}

\begin{figure*}
    \centering
    \includegraphics[width=0.8\textwidth]{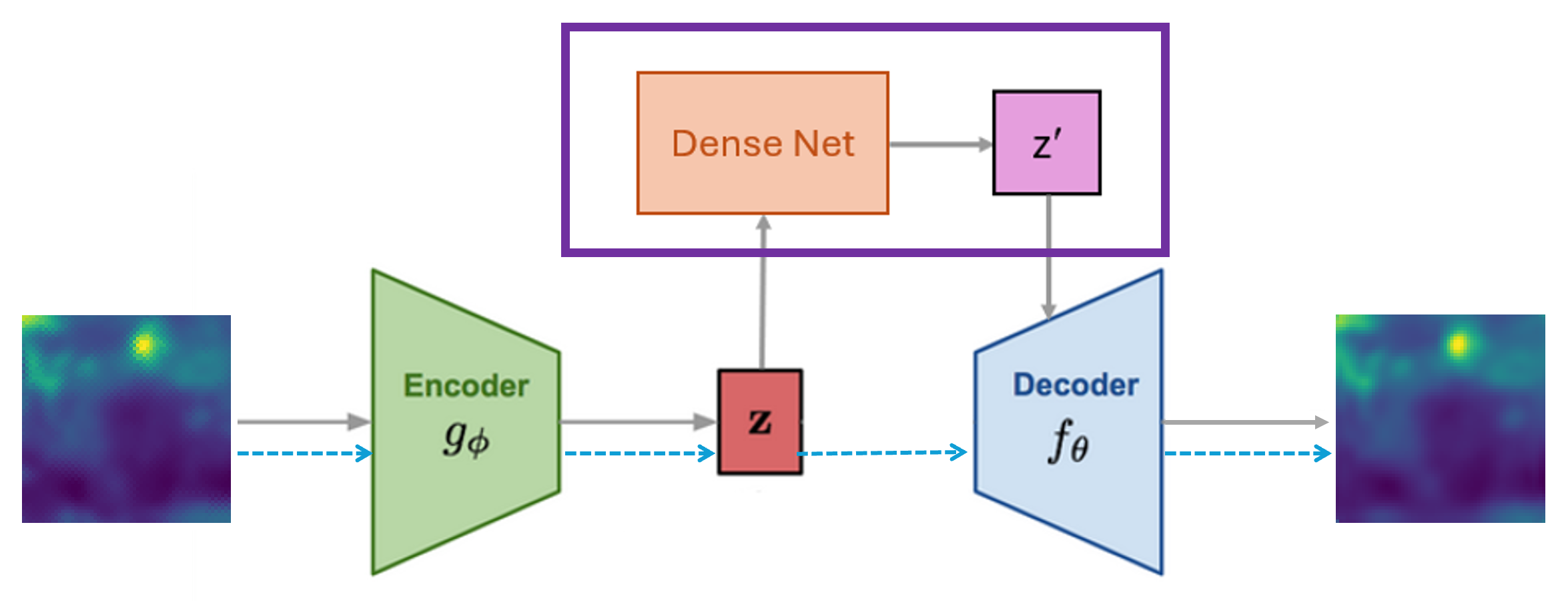}
    \caption{Architecture of our full pipeline. For the CAE network, the encoder compresses the input patch to a latent vector $(z)$, while the decoder reconstructs it back from the bottleneck. This path is shown with blue arrows. The latent space alignment path uses the encoder of the pretrained CAE (for the background reconstruction task) with the total patch as input, and the corresponding latent vector is passed through a dense network (purple box) to obtain a `background-aligned' latent $(z')$, which is then passed through the pretrained decoder of the same CAE. This path is shown with the grey arrow.}
    \label{fig:autoencoder}
\end{figure*}

While the CAE described in Section \ref{sec:CAE-train} is trained exclusively to reconstruct background patches (blue-dashed path in Figure \ref{fig:autoencoder}), our objective is to estimate and remove the background from the total-sky patches containing both diffuse emission and $\gamma$-ray sources. To achieve this without retraining the CAE, we freeze the weights of both the pre-trained encoder $(g_{\phi})$ and decoder $(f_{\theta})$, and perform an alignment task in the learned latent space (grey path in Figure \ref{fig:autoencoder}).  

Specifically, each total-sky patch is passed through the frozen encoder to obtain latent vectors $(z_{\mathrm{tot}})$. These are then fed into a dense (fully connected) neural network (highlighted by the purple box in Figure \ref{fig:aligned_reconstruction}), whose purpose is to map $z_{\mathrm{tot}}$ onto the background latent manifold by shifting it toward the latent representation of the corresponding ground-truth background patch. This alignment network consists of three hidden dense layers with 512, 256, and 128 neurons, respectively, each using ReLU activation and followed by a dropout layer with a rate of 0.2 to reduce overfitting and a final dense layer with a linear activation function to output the background-aligned latent vectors $(z')$. The dense network is trained using a combination of the Huber and cosine loss functions. Finally, the latent vector is passed through the frozen CAE decoder to reconstruct the estimated diffuse background map.

\section{Results}\label{sec:results}

\subsection{Investigating latent space}

\begin{figure*}
    \centering
    \includegraphics[width=0.45\textwidth]{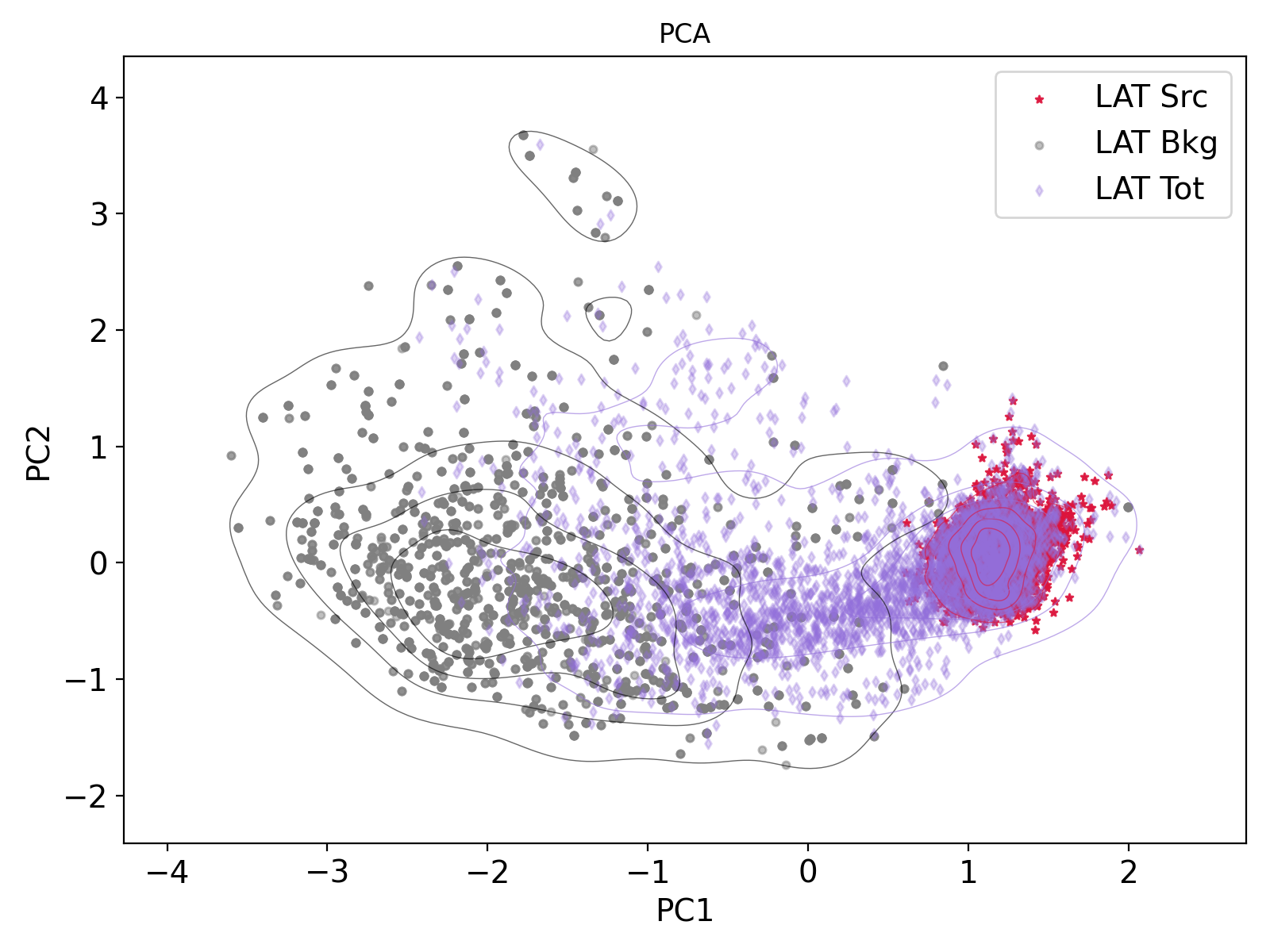}
    \includegraphics[width=0.45\textwidth]{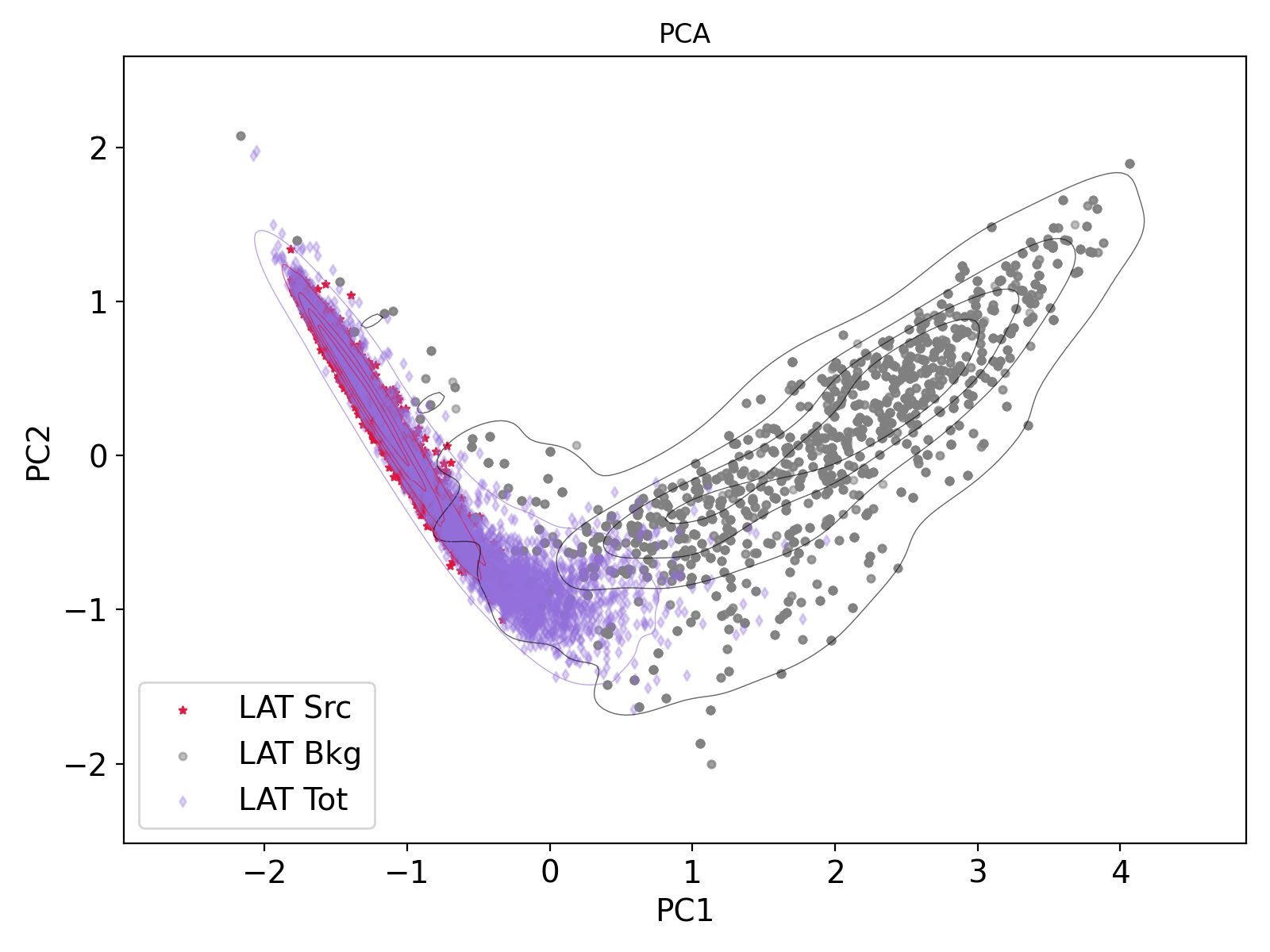}
    \caption{Visualizing the positions of the latent vectors in PCA space for source-only patches (red), background (grey), and total patches (purple) obtained from the same network with the same initializations with asinh (left) and sqrt (right) scaling. Background and sources form separate clusters while the total patches form a continuum connecting those clusters.}
    \label{fig:latent_space}
\end{figure*}

To investigate the learned representations of the CAE, we project the 192-dimensional latent vectors $(z)$ of the test set into 2D using Principal Component Analysis (PCA). In Figure \ref{fig:latent_space}, grey, pink and purple markers represent the background, source-only, and total patch latent vectors, respectively. The left panel shows the effect of arcsine hyperbolic scaling on the patches, while the right panel shows the effect of square root scaling.  

Although the CAE was trained exclusively to reconstruct diffuse IEM, without any exposure to source-only or total patches, or corresponding class labels, background and source-only patches naturally segregate into distinct clusters. This indicates that the encoder captures the underlying morphological and intensity characteristics of the background emission, mapping point source structure into a separate region of the latent manifold. 

\begin{figure*}
    \centering
    \includegraphics[width=0.9\textwidth]{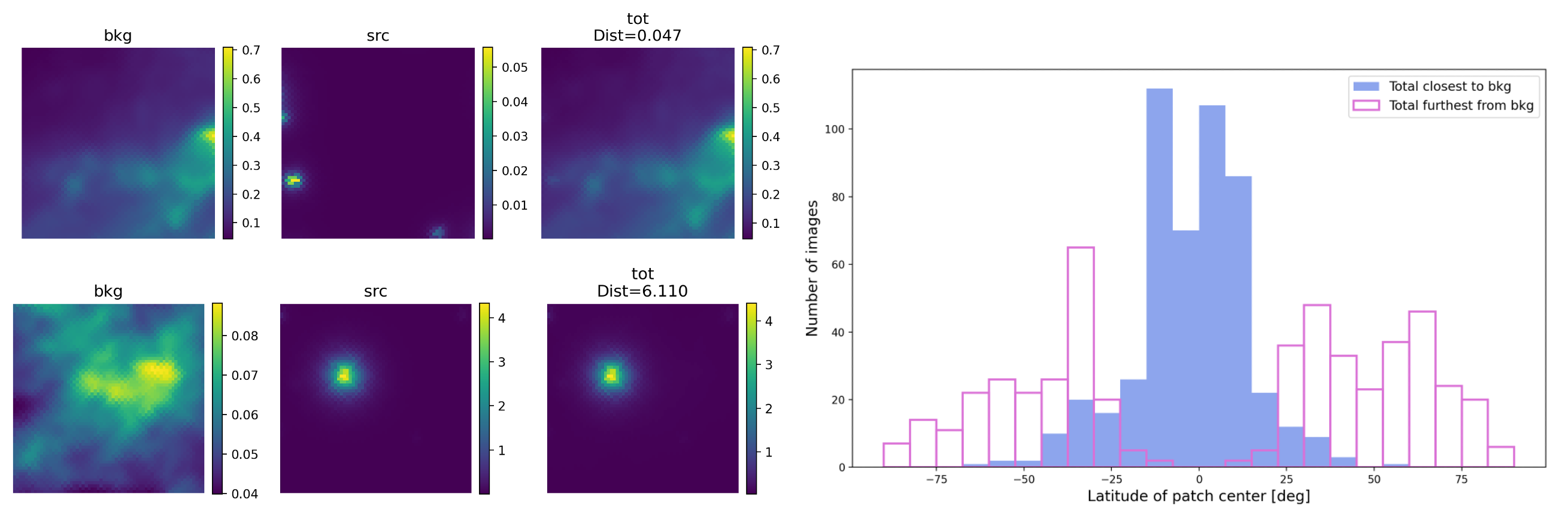}
    \caption{Left panel, top row: we show the total patch whose latent vector is closest to the corresponding background patch latent vector. This can be seen in the total patch counts (right) as dominated by background counts (left) with negligible contributions from the source (middle).
    Left panel, bottom row: same as top row but now for the largest distance. 
    Right panel: Distribution of Galactic latitudes of patch centres for total patches whose latent vectors are closest (blue) and furthest (magenta) from their corresponding background latent vectors. The total patches closest to the background in latent space are predominantly concentrated towards the Galactic plane, while the furthest ones are mostly located outside the Galactic plane.}
    \label{fig:histogram}
\end{figure*}

To quantify this behaviour on a patch-by-patch basis, we exploit the ground truth (available as they are simulated) and compute the pairwise Euclidean distance between the latent vectors of each total patch and its corresponding background component. We show examples of such patches in the left panel of Figure \ref{fig:histogram}. The top (bottom) row of Figure \ref{fig:histogram} shows two examples of the total and corresponding background pairs whose latent vectors were closest (farthest) in our test set. As expected, these pairs are strongly (weakly) dominated by the background emission. 

To further inspect, we plot the latitudes of the patch centers as shown in the right panel of Figure \ref{fig:histogram}, and it can be seen that total patches that are farthest from the background cluster are away from the galactic plane, while the total patches close to the latents of the background cluster are close to the galactic plane, where strong diffuse emission is prevalent.

\subsection{Latent space alignment}

\begin{figure}
    \centering
    \includegraphics[width=0.99\columnwidth]{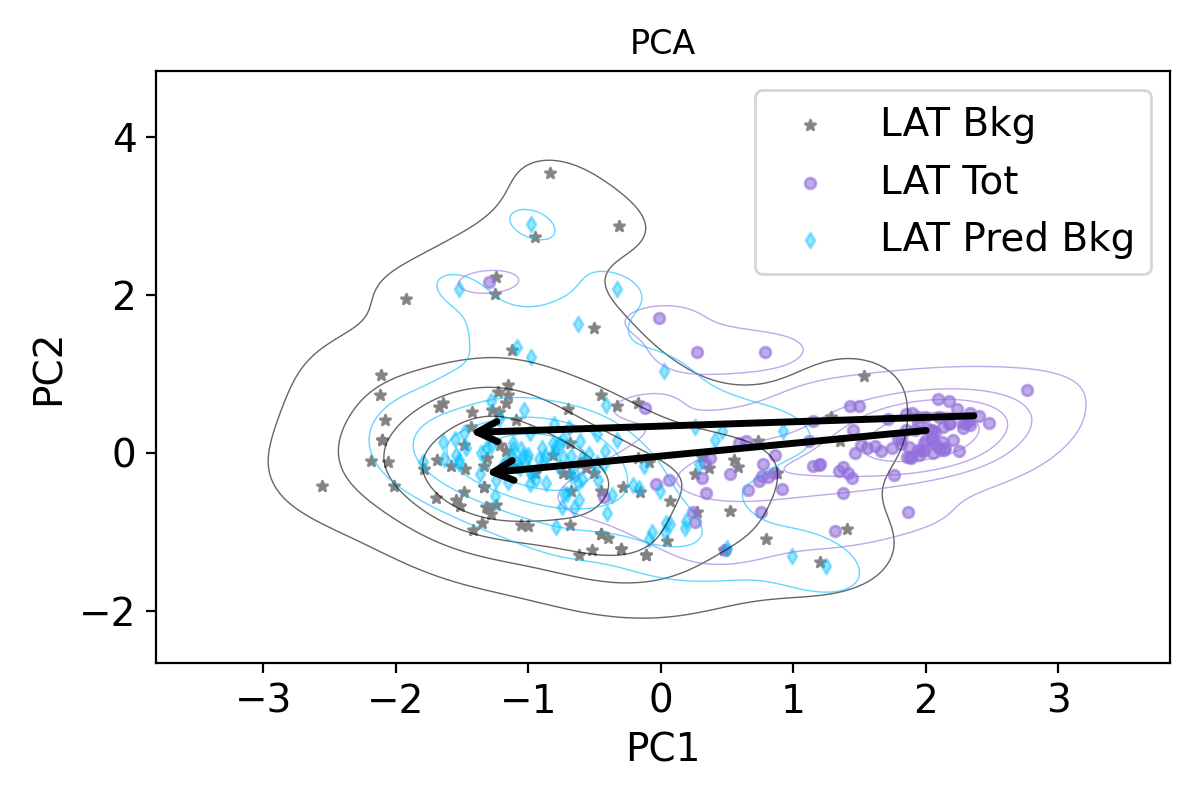}
    \caption{Examples of how latent alignment shifted the total latent vectors towards the background cluster are shown here. The test total-patch latent vectors (originally shown in purple) are now shifted (shown in blue) towards the background (shown in grey).
    Examples of two total patches in our test set are highlighted to show their respective shifted positions in the latent space with arrows.}
    \label{fig:latent_arrows}
\end{figure}

Building on the structured separation of the background and source-only patches in the CAE latent space, here we evaluate the performance of the trained dense alignment network in mapping the latent vectors of the total-sky patches $(z_\mathrm{tot})$ onto the background latent manifold. Figure \ref{fig:latent_arrows} shows the 2D PCA projection of the test set latent distributions for the true background (grey markers), total patches (purple), and the background-aligned latent vectors $(z')$ predicted by the dense net (cyan). Overall, the aligned distribution overlaps closely with the true background cluster, demonstrating that the network successfully shifts total-patch latents away from the source-dominated region towards the background manifold. To illustrate the transformation explicitly, two representative total patches are highlighted with arrows showing their displacements in the latent space (Figure \ref{fig:latent_arrows}). 

\begin{figure*}
    \centering
    \includegraphics[width=0.85\textwidth]{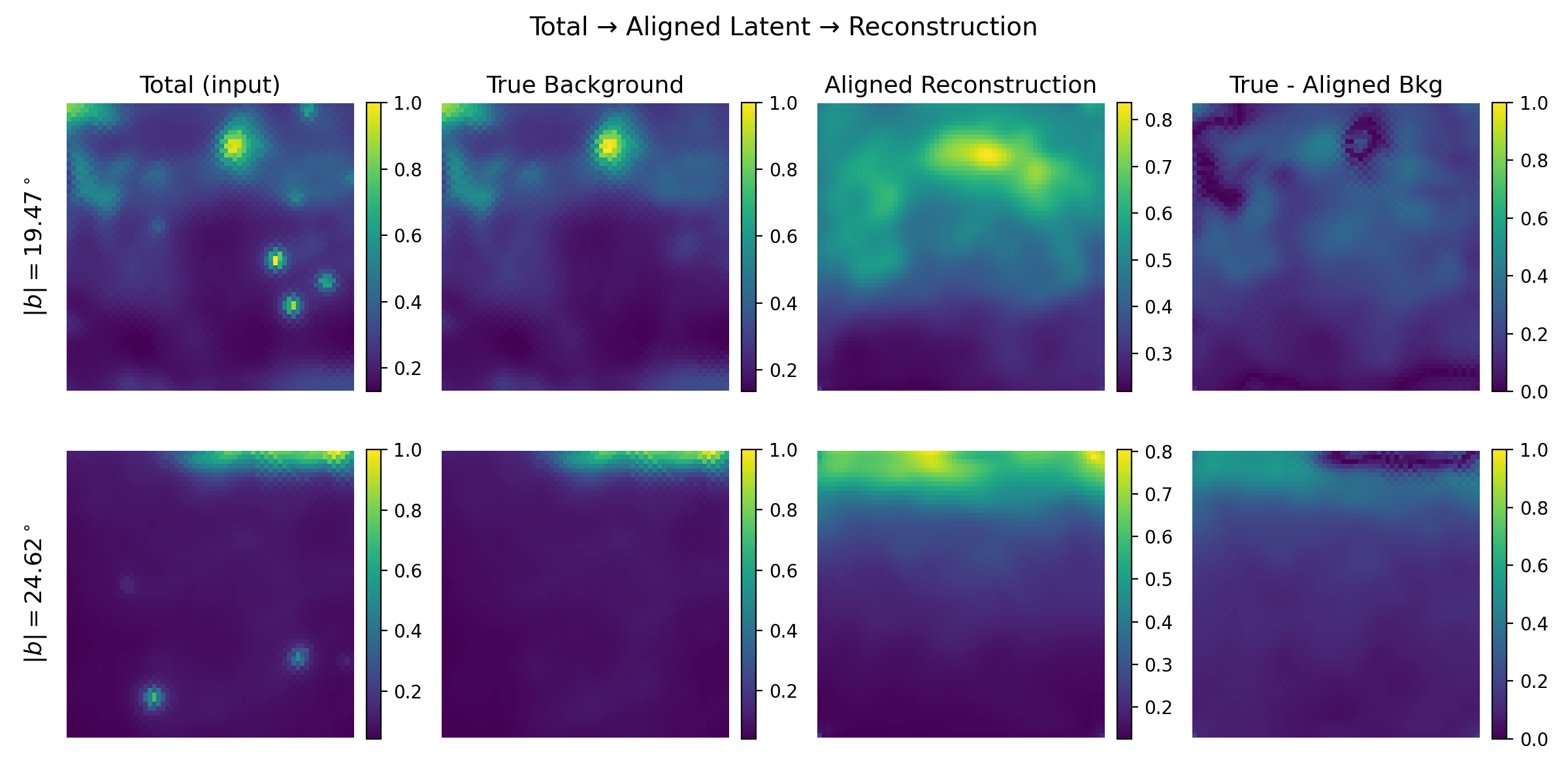}
    \caption{Image-space visualization after the latent space alignment task of example patches around the Galactic plane are shown here. From left to right, we have a total sky patch (as input), ground truth background, reconstructed background after passing the aligned latent vector $(z')$ through the pretrained CAE (titled `Aligned Reconstruction'), and the residual map (absolute) obtained by subtracting the aligned background from the ground truth, respectively.}
    \label{fig:aligned_reconstruction}
\end{figure*}

To check how these latent space shifts translate back into image space, the aligned latent vectors $(z')$ are then passed through the pretrained CAE decoder to reconstruct the corresponding diffuse background maps. Examples are shown here for the two representative patches (the same latent shifts are highlighted in Figure \ref{fig:latent_arrows}) in Figure \ref{fig:aligned_reconstruction}.  Qualitatively, as seen, the aligned reconstructions suppress the point-source emission and capture the broad large-scale morphology of the diffuse emission. Subtracting the aligned background from the original ground truth produces the residual maps (True - Aligned maps in Figure \ref{fig:aligned_reconstruction}); however, these results leave room for substantial improvements in the future. First, the decoded background reconstructions are smoother than the original IEM patches and fail to recover small-scale fluctuations, which then introduces diffuse residuals after subtraction. Second, because the dense alignment network is solely trained on latent-space matching while the CAE decoder was frozen, very small discrepancies in the aligned latent vectors can propagate into noticeable morphological mismatches in the pixel space. Finally, per-patch normalization $[0, 1]$ does not preserve the absolute photon-count scaling between total and background maps, which further degrades the quantitative accuracy of pixel-wise subtraction.

\section{Conclusion}\label{sec:concl}
 
In this work, we explored representation learning and latent space alignment as a proof-of-concept framework for separating diffuse IEM from point sources in the simulated Fermi-LAT data. By training a CAE exclusively on background patches, we demonstrated that the learned compressed representations form separate clusters for background and source-only populations without any supervision or class labels. Total sky-patches form a smooth continuum between these clusters according to their relative source-to-background dominance, also reflecting their positions in the sky (close or far from the Galactic plane). Building on this, we also show that a simple 3-layer alignment network can shift total-sky latents towards the background manifold, enabling decoded background estimation and source extraction via subtraction from the total image.    

Beyond background removal, these results highlight a broader principle: learning compact, structured representations of high-dimensional astrophysical data, in a foundation model way, can facilitate discoveries. Navigating and manipulating the low-dimensional latent manifold is computationally efficient and also provides diagnostics for anomalies. Unknown or faint $\gamma$-ray components such as possible signals from DM annihilation/decay, unresolved source populations, or systematic discrepancies between the IEM templates could naturally occupy distinct regions in the latent space. 

While this work demonstrates the possibility of background subtraction via latent space alignment, several improvements are needed to achieve quantitative precision. In future work, we plan to incorporate decoder-aware, image-space losses to mitigate fine-scale residuals, preserve absolute flux normalization, perform a thorough systematic architecture search and extend the framework across the full energy range and eventually for real observational data. More broadly, we aim to evolve this approach toward guided latent alignment within a conditional general generative and foundation-model framework, where rich, reusable latent representations of the $\gamma$-ray sky can be steered by physical metadata, energy and flux priors, multi-modal conditioning for general-purpose background modeling and new discovery.

\subsection*{\textit{Acknowledgments}}Part of this work was carried out by S.D. in partial fulfilment of the requirements for her Bachelor's thesis at the University of Nova Gorica, supported by FUNG. The work of S.B. and G.Z. was supported by the Slovenian Research Agency under grants P1-0031, N1-0344, and J1-60014. The work of D.M. is supported by the DFG grant MA 8279/3-1. G.P. acknowledges ISCRA for awarding this project access to the LEONARDO supercomputer, owned by the EuroHPC Joint Undertaking, hosted by CINECA (Italy).

\bibliographystyle{unsrt}
\bibliography{main}

\end{document}